\documentclass[11pt]{article}
\usepackage[margin=0.9in]{geometry}
\usepackage{amsmath,amssymb,amsthm,mathtools,bm}
\usepackage[T1]{fontenc}
\usepackage{lmodern,microtype}
\usepackage{tikz}
\usepackage[colorlinks=true,allcolors=blue]{hyperref}

\newtheorem{theorem}{Theorem}
\newtheorem{lemma}{Lemma}

\newcommand{\Prb}{\mathbb P}

\newcommand{\TV}{\operatorname{TV}}
\newcommand{\Unif}{\operatorname{Unif}}

\numberwithin{equation}{section}
\title{Nested Lattice Coding for Gaussian Rate--Distortion--Perception\\with Limited Common Randomness}
\author{Chao Tian}

\begin{document}
\maketitle
\begin{abstract}
We propose a nested-lattice construction attaining the optimal Gaussian rate--distortion--perception tradeoff under a quadratic Wasserstein constraint and limited common randomness. The fixed-representation interpolation principle allows us to consider two reconstruction endpoints, and the optimal tradeoff between distortion and perception can be achieved through interpolation between them. The proposed construction then combines posterior sampling on a coarse-lattice coset, direct entropy coding, and independent Gaussian noise at the decoder. Its analysis uses integrated $L^1$ flatness at two noise levels, rather than pointwise uniform flatness. 
\end{abstract}

\section{Introduction}

Lossy compression with a perception constraint balances reconstruction
accuracy with fidelity to the source distribution. Under squared-error
distortion and quadratic Wasserstein perception, the optimal tradeoff
also depends on the rate of common randomness shared between the
encoder and decoder. This tradeoff has a single-letter characterization
and an explicit solution for Gaussian sources \cite{qu2025rate}.
The objective of this work is to realize the Gaussian optimal RDP limit through a nested
lattice construction, accounting explicitly for communication,
common randomness, and private randomness.

The proposed construction follows the interpolation geometry of the
fixed-representation problem. A distortion-oriented reconstruction
and a perception-oriented reconstruction provide two endpoints.
Interpolating between them achieves the desired tradeoff. The optimal Gaussian couplings specify
the joint distributions that the lattice code needs to approximate. 
The lattice encoder uses a shared random index to select a coarse-lattice
coset within a shifted fine lattice. Given the source block, it samples
a point from that coset using discrete Gaussian weights derived from
the optimal Gaussian conditional distribution. The decoder recovers
the point, then scales it and adds independent Gaussian noise to form
the perception-oriented endpoint. An outer entropy code converts
sequences of sampled labels into fixed-length messages. A deterministic
schedule of shifts is selected to preserve the required average
performance while keeping the operational common randomness to the discrete coset indices.

The central analytical ingredient is integrated $L^1$ flatness at two
conditional Gaussian scales. Coarse-lattice flatness controls the
difference between the posterior sampler and the Gaussian source
coupling. Fine-lattice flatness controls the perception endpoint
conditional on the shift, which permits the subsequent selection of
a deterministic shift schedule. Clipping and moment estimates transfer
these distributional comparisons to squared-error distortion and
normalized Wasserstein perception. At the lattice volumes required
for the optimal rate, pointwise $L^\infty$ flatness can grow
exponentially, while integrated flatness can vanish.

The integrated $L^1$ flatness criteria and their $2\pi e$
volume-to-noise threshold were established by Luzzi et al. 
\cite{luzzi2023optimal}. 
Suitable nested lattices follow from the Construction-A result of \cite{luzzi2023optimal} or the secrecy-good polar lattice result of \cite{liu2018secrecy}. The latter connects the construction to polar secrecy
methods and polar lattice source coding
\cite{liu2021polar}. Related work by Lei et al.\
\cite{lei2026optimal} studies dithered nearest-neighbor lattice
quantization for the RDP problem. There are key differences between the proposed approach and that of \cite{lei2026optimal}, and an incompatibility in the pointwise-flatness bound in their proof is identified as a byproduct.

The rest of this article is organized as follows. 
Section~\ref{sec:background} reviews the RDP framework, interpolation,
and the Gaussian optimum. Section~\ref{sec:flatness} introduces the
lattice definitions and existence conditions.
Section~\ref{sec:scheme} specifies the encoder and decoder, and
Section~\ref{sec:main} proves asymptotic optimality and discusses the
flatness requirements. Section~\ref{sec:conclusion} concludes with
implementation questions. Appendix~\ref{app:polar} specializes the existing polar secrecy result to the required nested smoothing lattices, and Appendix~\ref{app:pointwise-flatness}
examines the pointwise-flatness behavior and its role in the
nearest-neighbor coding argument.

\section{Rate-Distortion-Perception and Interpolation Solution}
\label{sec:background}

In this section, we review the relevant results on rate-distortion-perception in the quadratic Wasserstein setting from the perspective of fixed and optimized representations, as well as the specialization for the Gaussian source setting. 

\subsection{The RDP Framework: Fixed and Optimized Representations}
\label{sec:fixedrep}

Throughout the RDP analysis, for vectors in the feature space $\mathbb R^d$, we use the
dimension-normalized Euclidean inner product and norm
\begin{equation}
    \langle x,y\rangle
    :=
    \frac{1}{d}x^{\mathsf T}y,
    \qquad
    \|x\|^2
    :=
    \langle x,x\rangle
    =
    \frac{1}{d}x^{\mathsf T}x.
\end{equation}
The Wasserstein distance $W_2$ is defined using the corresponding
normalized squared-Euclidean cost; when the dimension needs to be explicit, we
write $W_2^{(d)}$ on $\mathbb R^d$. The standard Euclidean norm, without normalization, will be denoted as $\|\cdot\|_2$ explicitly, which will sometimes be used for convenience. 

Let \(X=(X_1,X_2,\ldots,X_d)\in \mathbb{R}^d\) be a source block, let \(W\) denote the representation (i.e., potentially randomized message index) available to the
decoder, and let $U_c$ be the common randomness available at both the encoder and the decoder, which is independent of $X$. For this fixed encoder, define the MMSE
reconstruction block
\begin{equation}
    X_{\rm mmse}=\mathbb E[X\mid W,U_c].
\end{equation}
The corresponding distortion anchor is
\begin{equation}
    D_{\rm mmse}
    =
    \mathbb E\!\left[\|X-X_{\rm mmse}\|^2\right],
\end{equation}
and the corresponding perception anchor is
\begin{equation}
    P_{\rm mmse}
    =
    W_2^2(P_X,P_{X_{\rm mmse}}),
\end{equation}
where \(W_2\) denotes the Wasserstein distance with the same normalized squared
Euclidean cost. For convenience, let $X_p\sim P_X$ be a perfect-perception reconstruction produced directly from $X_{\rm mmse}$ that follows this optimal Wasserstein coupling. 

For this fixed representation, if arbitrary randomized post-processing of
\((W,U_c)\), using decoder-only randomness $U_p$ (independent of $X,W,U_c$), to produce $\widehat X $ is allowed at the decoder, the optimal distortion under the perception
constraint
\begin{equation}
    W_2^2(P_X,P_{\widehat X})\le P
\end{equation}
is achieved with the interpolating reconstruction
\begin{align}
X_\tau = (1-\tau)X_{\rm mmse}+\tau X_{\rm p}
\end{align}
for a suitable $\tau\in [0,1]$, which leads to
\begin{equation}
    D(P)
    =
    D_{\rm mmse}
    +
    \left[
        \left(
            \sqrt{P_{\rm mmse}}-\sqrt P
        \right)_+
    \right]^2 .
    \label{eq:fixed-representation-mmse-interpolation}
\end{equation}
It can be interpreted geometrically: Starting from the MMSE
reconstruction \(X_{\rm mmse}\), one transports its distribution toward the
source distribution using an optimal Wasserstein coupling and then interpolates
between the transported sample and \(X_{\rm mmse}\). Thus, for an ideal
decoder with unrestricted randomized post-processing, the fixed-representation
problem is reduced to the calculation of \(D_{\rm mmse}\) and
\(P_{\rm mmse}\).

The encoder-optimized problem is stronger:
\begin{equation}
    D^*(R,C,P)
    = \inf_{d\geq 1}\inf_{f\in \mathcal{F}_d(R,C)} \left\{D_{\rm mmse}(f)+\left[\left(\sqrt{P_{\rm mmse}(f)}-\sqrt P\right)_+\right]^2\right\},\label{eqn:RDPC}
\end{equation}
where $\mathcal F_d(R,C)$ denotes the class of possibly randomized
encoders for the source block $X$ with communication rate at most
$R$ and common-randomness rate at most $C$ bits per sample. More precisely, the message and common-randomness alphabets satisfy
\begin{align}
    \log_2|\mathcal W|\le dR,
    \qquad
    \log_2|\mathcal U_c|\le dC.
\end{align}
The two rate budgets enter the problem in different ways. Since the shared
randomness $U_c$ is independent of the source block $X$, the decoder's
information $(W,U_c)$ satisfies
\begin{align}
I(X;W\mid U_c)\le H(W\mid U_c)\le dR.
\end{align}
A perception endpoint $X_{\rm p}$ generated by the decoder can depend
on both the message and the shared randomness. Thus
\begin{align}
 I(X_{\rm p};W,U_c)\le H(W,U_c)
 =H(W\mid U_c)+H(U_c)\le d(R+C).
\end{align}

To connect the block code to the information-theoretic single-letter characterization \cite[Theorem~1]{qu2025rate},
write the i.i.d.\ source block as $X=(X_1,\ldots,X_d)$ and its
perfect-perception reconstruction as $X_{\rm p}\sim P_{X}$.
For each coordinate, let
\begin{align}
    Y_i := \mathbb E[X_i\mid W,U_c].
\end{align}
Thus $Y=(Y_1,\ldots,Y_d)$ is precisely the block reconstruction
$X_{\rm mmse}$. Let $L$ be uniform on $\{1,\ldots,d\}$ and independent
of all coding variables, and define
\begin{align}
    \mathsf{X}:=X_L,\qquad \mathsf{Y}:=Y_L,\qquad \mathsf{X}_{\rm p}:=X_{{\rm p},L}.
\end{align}
Since $\mathsf{Y}=\mathbb E[X_L\mid W,U_c,L]$, the tower property gives
$\mathbb E[\mathsf{X}\mid \mathsf{Y}]=\mathsf{Y}$. Moreover, the elements of the source vector are i.i.d.,
and perfect perception gives the same i.i.d. distribution to the reconstruction. The rate constraints in the single-letter form are
\begin{align}
 I(\mathsf{X};\mathsf{Y}) \le R,\quad 
 I(\mathsf{Y};\mathsf{X}_{\rm p})  \le R+C.\label{eqn:rateconstraint}
\end{align}

The code therefore induces two single-letter couplings, $(\mathsf{X},\mathsf{Y})$ and
$(\mathsf{Y},\mathsf{X}_{\rm p})$, with a common marginal $P_{\mathsf Y}$. These couplings retain
the block code's normalized distortion and displacement:
\begin{align}
 \mathbb E[(\mathsf{X}-\mathsf{Y})^2]=D_{\rm mmse},\quad
 \mathbb E[(\mathsf{X}_{\rm p}-\mathsf{Y})^2]=P_{\rm mmse}. \label{eqn:DPconstraint}
\end{align}
Both pairwise distributions can be preserved while drawing $\mathsf{X}$ and $\mathsf{X}_{\rm p}$
conditionally independently given $\mathsf Y$, yielding the Markov chain
$\mathsf{X}-\mathsf{Y}-\mathsf{X}_{\rm p}$. The coding theorem of \cite[Theorem~1]{qu2025rate} gives
\begin{align}
    D^*(R,C,P)
    = \inf \left\{
        \mathbb E[(\mathsf X-\mathsf Y)^2]
        +
        \left(
            \sqrt{\mathbb E[(\mathsf X_{\rm p}-\mathsf Y)^2]}
            - \sqrt P
        \right)_+^2
    \right\},
\end{align}
where the infimum is over the two couplings described above, with
$\mathsf X$ and $\mathsf X_{\rm p}$ both having the same distribution as $P_{X_1}$,
$\mathbb E[\mathsf X\mid\mathsf Y]=\mathsf Y$, and satisfying the mutual
information constraints in (\ref{eqn:rateconstraint}).

\subsection{Gaussian RDP with Finite Common Randomness}
\label{sec:gaussian-rdp}

Consider the i.i.d.\ zero-mean Gaussian source with variance $\sigma^2$. We now review the two single-letter
couplings $(\mathsf X,\mathsf Y)$ and $(\mathsf Y,\mathsf X_{\rm p})$
that attain the optimum in \cite[Theorem~2]{qu2025rate}.

Fix $R>0$ and $0\le C<\infty$. 
To construct $\mathsf Y$ and $\mathsf X_{\rm p}$, define the correlation coefficients and set them as follows
\begin{align}
    \rho_{0}:=\operatorname{corr}(\mathsf X,\mathsf Y)=\sqrt{1-2^{-2R}},\qquad
    \rho_{p}:=\operatorname{corr}(\mathsf Y,\mathsf X_{\rm p})=\sqrt{1-2^{-2(R+C)}}.\label{eqn:rhos}
\end{align}
Then let $\mathsf Y\sim\mathcal N(0,\sigma^2\rho_{0}^2)$, and conditional on $\mathsf Y=y$, draw $\mathsf X$ and $\mathsf X_{\rm p}$ independently
according to
\begin{align}
    \mathsf X\mid (\mathsf Y=y)
    &\sim \mathcal N\!\left(y,\sigma^2(1-\rho_{0}^2)\right),
    \label{eq:gaussian-source-coupling}\\
    \mathsf X_{\rm p}\mid (\mathsf Y= y)
    &\sim \mathcal N\!\left(\frac{\rho_{\rm p}}{\rho_{0}}y,\sigma^2(1-\rho_{\rm p}^2)\right).
    \label{eq:gaussian-endpoint-coupling}
\end{align}
The first coupling gives $\mathbb E[\mathsf X\mid \mathsf Y]=\mathsf Y$, and the second gives
$\mathsf X_{\rm p}\sim\mathcal N(0,\sigma^2)$, so the perception endpoint
has the source distribution. It can be shown that 
\begin{align}
    I(\mathsf X;\mathsf Y)=-\frac12\log_2(1-\rho_0^2)=R,\qquad
    I(\mathsf Y;\mathsf X_{\rm p})=-\frac12\log_2(1-\rho_{\rm p}^2)=R+C.
\end{align}

The first coupling determines the distortion anchor,
\begin{equation}
    D_0(R):=\mathbb E[(\mathsf X-\mathsf Y)^2]
          =\sigma^2(1-\rho_0^2)=\sigma^2 2^{-2R}.
\end{equation}
The second determines the displacement from $\mathsf Y$ to the
perfect-perception endpoint, which gives
\begin{equation}
    P_0(R,C):=\mathbb E[(\mathsf{X}_{\rm p}-\mathsf{Y})^2]
            =\sigma^2(1+\rho_0^2-2\rho_0\rho_{\rm p}).
\end{equation}
These quantities lead to the Gaussian distortion--rate--perception function
\begin{equation}
    D_{\rm G}^*(R,C,P)
    =D_0(R)
     +\left[\sqrt{P_0(R,C)}-\sqrt P\right]_+^2 .
    \label{eq:gaussian-rdp}
\end{equation}

\section{Lattices, Sublattices, and Flatness}\label{sec:flatness}

We review concepts related to lattices and lattice Gaussians that are instrumental in the construction.

\subsection{Lattice Gaussians and Flatness}

The encoder maps a source block $X\in\mathbb R^d$ to a lattice-valued approximation of the Gaussian auxiliary $Y$. To introduce the encoding 
procedure, let $\Lambda=B\mathbb Z^d\subset\mathbb R^d$ be a full-rank
lattice. Let $F_\Lambda$ be a fundamental region of the lattice, and write 
$V(\Lambda)=|\det B|$ for its volume.

For $t>0$, let $f_t$ be the density of a Gaussian distribution $\mathcal N(0,t^2I_d)$ and
let $f_{t,\Lambda}$ be its periodization over $\Lambda$ (see \cite{ling2014semantically}):
\begin{align}
    f_t(x)
    &= (2\pi t^2)^{-d/2}
       \exp\!\left(-\frac{\|x\|_2^2}{2t^2}\right),\\
    f_{t,\Lambda}(u)
    &= \sum_{\lambda\in\Lambda} f_t(u-\lambda).
\end{align}
If $Z_t\sim\mathcal N(0,t^2I_d)$, then $Z_t\bmod\Lambda$ has density
$f_{t,\Lambda}$ on $F_\Lambda$. For a Gaussian centered at $m$, the corresponding residue density
at $u$ is $f_{t,\Lambda}(u-m)$.

For a shift $w\in\mathbb R^d$ and a center $m\in\mathbb R^d$, define
the discrete Gaussian on $w+\Lambda$ by assigning to each point
$w+\lambda$, $\lambda\in\Lambda$, the probability
\begin{equation}
    D_{w+\Lambda,t,m}(w+\lambda)
    :=
    \frac{f_t(w+\lambda-m)}
         {\displaystyle\sum_{\ell\in\Lambda} f_t(w+\ell-m)}
    =
    \frac{f_t(w+\lambda-m)}{f_{t,\Lambda}(w-m)}.
    \label{eq:discretegaussian}
\end{equation}

The distribution $f_{t,\Lambda}$ over a fundamental region is not uniform, and flatness factors were introduced to reflect how close it is to uniformity \cite{luzzi2023optimal,ling2014semantically,liu2021polar,LiuLyuLingBai2024}. Flatness can be defined in different ways; we mainly need the 
$L^1$ flatness factor, but the KL flatness factor can provide a bound (see \cite{luzzi2023optimal}):
\begin{align}
    \varepsilon^1_\Lambda(t)
    &= \int_{F_\Lambda}
       \left|f_{t,\Lambda}(u)-V(\Lambda)^{-1}\right|\,du,
       \label{eq:l1}\\
    \varepsilon^{\rm KL}_\Lambda(t)
    &= \int_{F_\Lambda} f_{t,\Lambda}(u)
       \ln\!\left(V(\Lambda)f_{t,\Lambda}(u)\right)\,du.
       \label{eq:flat-kl}
\end{align}
The KL divergence is measured in nats for the entire $d$-dimensional
block. They satisfy
\begin{equation}
    \varepsilon^1_\Lambda(t)\le\sqrt{2\varepsilon^{\rm KL}_\Lambda(t)}.
    \label{eq:flat-relations}
\end{equation}
Both flatness factors are nonincreasing in $t$. Indeed, for $t'>t$,
the residue at scale $t'$ can be obtained from the residue at scale
$t$ by adding independent Gaussian noise of covariance
$(t'^2-t^2)I_d$ and reducing modulo $\Lambda$. This operation leaves
the uniform distribution invariant, so data processing gives the claim for
both $L^1$ distance and KL divergence.

\subsection{Nested Lattices and Cosets}
\label{sec:nested-lattices}

Let $\Lambda_c\subseteq\Lambda_f\subset\mathbb R^d$ be full-rank
lattices. We call $\Lambda_c$ the coarse lattice and $\Lambda_f$
the fine lattice. Two points of $\Lambda_f$ belong to the same
coset of $\Lambda_c$ if their difference lies in $\Lambda_c$.
Let $V_c:=V(\Lambda_c)$ and $V_f:=V(\Lambda_f)$ denote the
fundamental volumes of the coarse and fine lattices, respectively.
The number of cosets of $\Lambda_c$ in $\Lambda_f$ is
\begin{align}
    K=|\Lambda_f/\Lambda_c|=\frac{V_c}{V_f}. 
\end{align}

Choose one representative $b_j\in\Lambda_f$ from each coset,
$j=1,\ldots,K$. For any fixed shift $u\in\mathbb R^d$, the shifted
fine lattice has the disjoint decomposition
\begin{align}
    u+\Lambda_f
    =\bigsqcup_{j=1}^K \bigl(u+b_j+\Lambda_c\bigr).
\end{align}
Thus, if $G_c$ is a basis matrix of $\Lambda_c$, every point
$\lambda\in u+\Lambda_f$ has a unique representation
\begin{align}
    \lambda=u+b_j+G_c z,
    \qquad j\in\{1,\ldots,K\},\quad z\in\mathbb Z^d.
\end{align}
The index $j$ specifies the coset, and $z$ specifies the point
within that coset. More advanced properties of lattices can be found in \cite{conway_sloane}.

\subsection{Existence of Good Nested Lattices}

The code requires a nested pair $\Lambda_c\subseteq\Lambda_f$ that
satisfies two conditions simultaneously. The coarse and fine lattices
must have small $L^1$ flatness factors at the respective Gaussian
scales $t_c$ and $t_f$. Their fundamental volumes must also give the
desired number of cosets, since the common-randomness rate is
$d^{-1}\log_2|\Lambda_f/\Lambda_c|$. The following lemma provides
both properties.

\begin{lemma}[Nested $L^1$-smoothing lattices]\label{lem:exist}
Fix $t_c\ge t_f>0$ and a volume slack $\eta>0$. There exists a
sequence of full-rank lattice pairs
$\Lambda_{c,d}\subseteq\Lambda_{f,d}\subset\mathbb R^d$, with
$d\to\infty$, such that
\begin{align}
    \frac1d\log_2 V(\Lambda_{c,d})
    &= \frac12\log_2(2\pi e t_c^2)-\eta+o(1),
    \label{eq:volc}\\
    \frac1d\log_2 V(\Lambda_{f,d})
    &= \frac12\log_2(2\pi e t_f^2)-\eta+o(1),
    \label{eq:volf}
\end{align}
and
\begin{align}
    \varepsilon^1_{\Lambda_{c,d}}(t_c)
    +\varepsilon^1_{\Lambda_{f,d}}(t_f)\longrightarrow 0.
\end{align}
When $t_c=t_f$, the two lattices can be chosen as the same.
\end{lemma}

\paragraph{Existence via Construction~A.}
Lemma~\ref{lem:exist} follows by specializing the nested-lattice
construction of \cite[Appendix~D]{luzzi2023optimal}. Identify their
outer lattices $\Lambda_1$ and $\Lambda_3$ with $\Lambda_f$ and
$\Lambda_c$, respectively, and choose their volume parameters as
$P_1=2^{-2\eta}t_f^2$ and $P_3=2^{-2\eta}t_c^2$.
Their volume limits give \eqref{eq:volc}--\eqref{eq:volf}, while
the positive slack places both volume-to-noise ratios strictly below
$2\pi e$. The resulting KL flatness vanishes at the respective
scales, and \eqref{eq:flat-relations} gives the required $L^1$
flatness. When the scales coincide, the same lattice can be used.

\paragraph{Polar alternative via secrecy-good lattices.}
Liu et al. established vanishing mod-lattice capacity and
KL divergence for polar secrecy lattices
\cite[Definition~2 and Remark~3]{liu2018secrecy}.
Appendix~\ref{app:polar} states this result as
Theorem~\ref{thm:polar-secrecy-input} and specializes the construction
at $2^{-\eta}t_c$ and $2^{-\eta}t_f$ on a common partition chain.
Gaussian degradation gives the required nesting, their volume limits
give \eqref{eq:volc}--\eqref{eq:volf}, and
\eqref{eq:flat-relations} yields $L^1$ flatness.

\section{The Lattice Code Construction}\label{sec:scheme}

The code uses a single transmitted representation for the two reconstruction
endpoints of Section~\ref{sec:fixedrep}, based on a lattice/sublattice structure. Roughly speaking, a shared random index selects 
a coarse-lattice coset inside a shifted fine lattice. The encoder samples one point of that
coset and sends its label within that coset. The decoder recovers the point from the shared random
index and the label, then uses it to form both endpoints. In order to account for the rate, an outer layer entropy code over multiple $d$-sample source blocks is used. 

We denote the two endpoints produced by the lattice decoder by
$\widetilde X_0$ and $\widetilde X_{\rm p}$. The distortion-oriented
endpoint $\widetilde X_0$ approximates the Gaussian auxiliary $Y$,
while the perception-oriented endpoint $\widetilde X_{\rm p}$ is
constructed to approximate the Gaussian endpoint coupling
$(Y,X_{\rm p})$. The final reconstruction is an interpolation between
these two endpoints.

\subsection{From the Gaussian Couplings to Lattice Code}
\label{sec:translatingGaussian}

Fix $R>0$ and $0\le C<\infty$, and let $\rho_0$ and $\rho_{\rm p}$
be the correlation coefficients defined in
Section~\ref{sec:gaussian-rdp}. Form the vectors
$X,Y,X_{\rm p}\in\mathbb R^d$ from $d$ independent copies of the
optimal Gaussian triple $(\mathsf X,\mathsf Y,\mathsf X_{\rm p})$.
We first identify the Gaussian vector whose conditional distribution the
lattice encoder will approximate.

By \eqref{eq:gaussian-source-coupling} and \eqref{eq:gaussian-endpoint-coupling}, we can write the block-wise representation as
\begin{equation}
    X = Y+Z_0,
    \qquad
    X_{\rm p}=\frac{\rho_{\rm p}}{\rho_0}Y+Z_{\rm p},
    \label{eq:lattice-gaussian-endpoints}
\end{equation}
where $Z_0\sim N(0,\sigma^2(1-\rho_{0}^2)I_d)$ and $Z_{\rm p}\sim\mathcal N(0,\sigma^2(1-\rho_{\rm p}^2)I_d)$, which are 
independent of $Y$, and $Z_0,Z_{\rm p}, Y$ are mutually independent. Since $\mathbb E[X\mid Y]=Y$, the lattice decoder uses an approximation to $Y$ as its distortion-oriented endpoint.
It forms the perception-oriented endpoint by scaling this
approximation by $\rho_{\rm p}/\rho_0$ and adding an independent
draw of $Z_{\rm p}$, following the second identity in
\eqref{eq:lattice-gaussian-endpoints}.

The two Gaussian couplings also determine the scales at which the
coarse and fine lattices must satisfy the flatness conditions of
Lemma~\ref{lem:exist}. By Gaussian conditioning,
\begin{align}
    Y\mid (X=x)
    &\sim \mathcal N\!\left(\rho_0^2x,t_c^2 I_d\right),
    & t_c^2 &= \sigma^2\rho_0^2(1-\rho_0^2),
    \label{eq:gaussian-encoder-conditional}\\
    Y\mid (X_{\rm p}=x_{\rm p})
    &\sim \mathcal N\!\left(\rho_0\rho_{\rm p}x_{\rm p},t_f^2 I_d\right),
    & t_f^2 &= \sigma^2\rho_0^2(1-\rho_{\rm p}^2).
    \label{eq:gaussian-perception-conditional}
\end{align}
The first relation gives the Gaussian weights used by the encoder to
sample a point on a coarse-lattice coset. The conditional distribution of $Y$ given
$X_{\rm p}=x_{\rm p}$ enters the perception analysis. 
Under the ideal Gaussian coupling, it has scale $t_f$, so the flatness of
$\Lambda_f$ at $t_f$ controls how close the conditional distribution
of $Y\bmod\Lambda_f$ is to uniform on $F_{\Lambda_f}$. We shall revisit this 
point after the coding functions are made more precise.

In the lattice code, choose $\Lambda_c\subseteq\Lambda_f\subset\mathbb R^d$ according
to Lemma~\ref{lem:exist} at the scales $t_c$ and $t_f$, with the same positive volume slack.
The common randomness is $U_c=J$, uniform on the $K$ cosets and independent of $X$. 
Combining (\ref{eqn:rhos}), (\ref{eq:volc}), and (\ref{eq:volf}), we have 
\begin{equation}
    \frac{1}{d}\log_2 K=  \frac1d\log_2|\Lambda_{f,d}/\Lambda_{c,d}|
     =\frac12\log_2\frac{t_c^2}{t_f^2}+o(1)
    = C+o(1).
\end{equation}
When $C=0$, the scales coincide, and we can take $\Lambda_c=\Lambda_f$
and $J=1$. 

\subsection{Encoder: Sampling and Label Compression}
\label{sec:encoder}

The encoder has an inner code layer and an outer code layer, for quantization and entropy coding, respectively. 

\paragraph{Inner code.}

Given $X=x$, the encoder approximates the Gaussian conditional distribution
of $Y$ in \eqref{eq:gaussian-encoder-conditional} by sampling on a shifted lattice. 
The shared index $J=j$ selects the coset
$u+b_j+\Lambda_c$. Here $u\in F_{\Lambda_f}$ is the shift specified
for this block by the code and known to both terminals.
In Section~\ref{sec:main}, it will become clear that a deterministic schedule of such shifts
can be found by taking an average over $u$.

\begin{figure}[!tb]
\centering
\begin{tikzpicture}[x=1.20cm,y=1.20cm, font=\small]
 \definecolor{cosetblue}{RGB}{30,94,150}
 \definecolor{softgray}{RGB}{159,169,181}
 \definecolor{centerred}{RGB}{169,62,42}
 \draw[->,black!60] (-1.55,0) -- (4.6,0) node[right] {$y_1$};
 \draw[->,black!60] (0,-1.65) -- (0,2.95) node[above] {$y_2$};
 \foreach \t in {-1,1,2,3,4}
   \draw[black!65] (\t,-0.045) -- (\t,0.045)
     node[above=4pt,font=\scriptsize] {$\t$};
 \foreach \t in {-1,1,2}
   \draw[black!65] (0.045,\t) -- (-0.045,\t)
     node[left=1pt,font=\scriptsize] {$\t$};
 \begin{scope}
  \clip (-1.55,-1.65) rectangle (4.32,2.74);
  \foreach \i in {-4,...,5}{
   \foreach \k in {-3,...,4}{
    \fill[softgray] ({\i+0.5*\k},{0.8660254*\k})
         circle[radius=1.35pt];
   }
  }
  \coordinate (center) at (1.62,0.94);
  \foreach \radius in {0.43,0.88,1.34}
   \draw[centerred!60,densely dashed] (center) circle[radius=\radius cm];
  \foreach \i in {-3,...,3}{
   \foreach \k in {-2,...,2}{
    \fill[cosetblue] ({1+2*\i+\k},{1.7320508*\k})
         circle[radius=2.1pt];
   }
  }
  \coordinate (L) at (1,0);
  \draw[cosetblue,thick] (L) circle[radius=4pt];
  \fill[centerred] (center) circle[radius=2.3pt];
 \end{scope}
 \fill (0,0) circle[radius=1.55pt]
   node[above left=-1pt,font=\scriptsize] {$(0,0)$};
 \node[above right=1pt,centerred,fill=white,inner sep=1pt]
      at (center) {$\rho_0^2x$};
 \node[below=3pt,cosetblue] at (L) {$L$};
\end{tikzpicture}
\caption{Encoding with $\Lambda_f=A_2$ and $\Lambda_c=2A_2$, where
$A_2$ has basis $e_1=(1,0)$, $e_2=(1/2,\sqrt{3}/2)$. The four cosets,
represented in order by $0,e_1,e_2,e_1+e_2$, require two shared bits per
block. With $u=0$ and $J=2$, the eligible points form the blue coset $e_1+2A_2$.
The dashed circles are Gaussian density contours centered at $\rho_0^2x$.
The circled draw $L=e_1=(1,0)$ has within-coset label $z=(0,0)$.}
\label{fig:a2-encoding}
\end{figure}
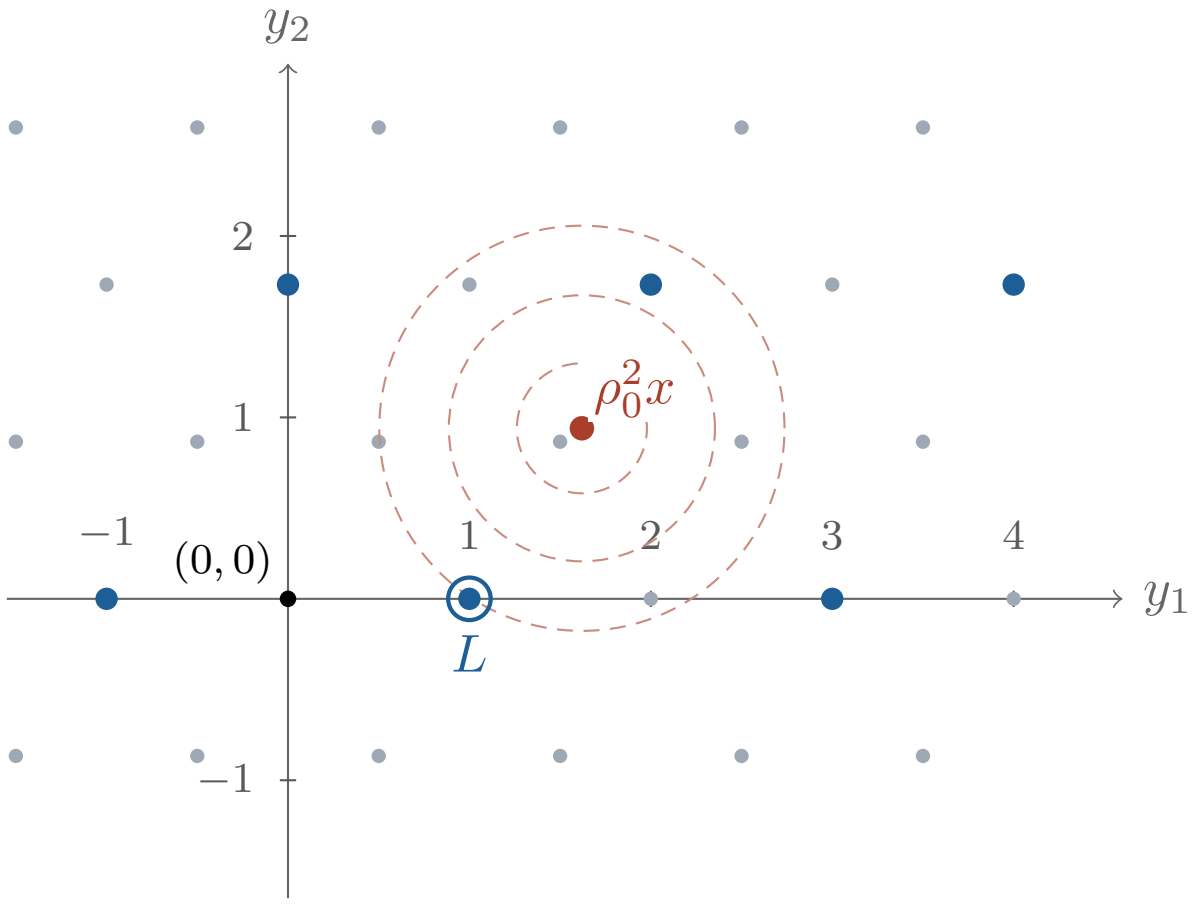

The sampling distribution of the encoder is the discrete
Gaussian in \eqref{eq:discretegaussian} with shift $w=u+b_j$,
lattice $\Lambda=\Lambda_c$, scale $t=t_c$, and center $m=\rho_0^2x$.
Thus, for each $\lambda\in\Lambda_c$,
\begin{equation}\label{eq:encoder}
  \Prb\{L=u+b_j+\lambda\mid X=x,J=j\}
  =\frac{f_{t_c}(u+b_j+\lambda-\rho_0^2x)}
         {f_{t_c,\Lambda_c}(u+b_j-\rho_0^2x)}.
\end{equation}
The numerator is the conditional density of $Y\mid X=x$ from
\eqref{eq:gaussian-encoder-conditional} evaluated at the candidate
point $u+b_j+\lambda$. The denominator sums these weights over
$\lambda\in\Lambda_c$. See Figure~\ref{fig:a2-encoding} for an illustration. The sampled point $L$ plays the role of $Y$ in the Gaussian block
coupling $(X,Y)$. Indeed, conditional on $X=x$ and on the residue
$Y\bmod\Lambda_c$ selecting the same coset $u+b_j+\Lambda_c$,
the Gaussian model assigns exactly the probabilities in
\eqref{eq:encoder}. As shown in Section~\ref{sec:main}, after
averaging over a uniform shift $u\in F_{\Lambda_f}$, the joint distribution of $(X,L)$ indeed approximates that of $(X,Y)$.

To avoid an infinite number of index labels, fix a cutoff $B>\sigma\rho_0$, independently of \(d,m,k\), where \(m,k\) are introduced below and $\sigma\rho_0$ is the standard
deviation of each coordinate of $Y$. If $\|L\|_2\le B\sqrt d$, the
encoder sends the unique integer label $W=z$ satisfying
$L=u+b_j+G_cz$. Otherwise it sends the overflow symbol $W=\star$.
For each $j$, the cutoff leaves only finitely many labels. If a single block 
is transmitted on its own, a conditional prefix
code uses at most $H(W\mid J)+1$ bits in expectation at the given
shift. For a fixed-length code, an outer layer entropy coding is required.

\paragraph{Outer code.}
Use the shift schedule $(u_1,\ldots,u_m)$ once on $m$ independent
source blocks, each of $d$ source samples, drawing an independent 
shared coset index and using fresh encoder randomness for each block. Write $W_i,J_i$ for the label
and coset index at shift $u_i$ for the $i$-th block. Repeat this schedule independently
$k$ times, and the resulting code has an overall blocklength of $N=kmd$. Within one schedule, 
the pairs $(W_i,J_i)$ are independent, but their joint distribution may depend on the scheduled shifts $u_i$, so the
conditional entropy of the label sequence is
\begin{align}
    h:=\sum_{i=1}^m H(W_i\mid J_i).
\end{align}
Repeating the same schedule $k$ times gives $k$ i.i.d.\ copies
of the entire vector $(W_1,J_1,\ldots,W_m,J_m)$.

Fix a rate slack $\delta>0$ in bits per source sample. For each
sequence of shared indices, the terminals enumerate in an agreed order
all label sequences whose conditional probability given those indices
is at least $2^{-k(h+md\delta)}$. The encoder sends the index of the
observed sequence in this list, reserving one exception index for the
case where the sequence is absent. Since the conditional probabilities
sum to one, each list contains at most $2^{k(h+md\delta)}$ entries.
Thus the transmitted message $M$ has a fixed alphabet $\mathcal M$
whose cardinality satisfies
\begin{align}
   \frac{1}{N}\log_2|\mathcal M|
   \le \frac{1}{N}\log_2\!\left(2^{k(h+md\delta)}+1\right)
   = \frac{h}{md}+\delta+o(1).
\end{align}
For fixed $d$ and schedule, the negative log conditional probability of the label sequence is a sum of $k$ independent, identically distributed
terms of mean $h$, one per repetition. Hence the probability of
using the exception index tends to zero as $k\to\infty$. The inner
symbol $\star$ is an ordinary label in this outer code.
Section~\ref{sec:main} bounds $h/(md)$ and shows that the contribution
of outer decoding failures to distortion and perception vanishes.

\subsection{Decoder: Endpoints and Interpolation}

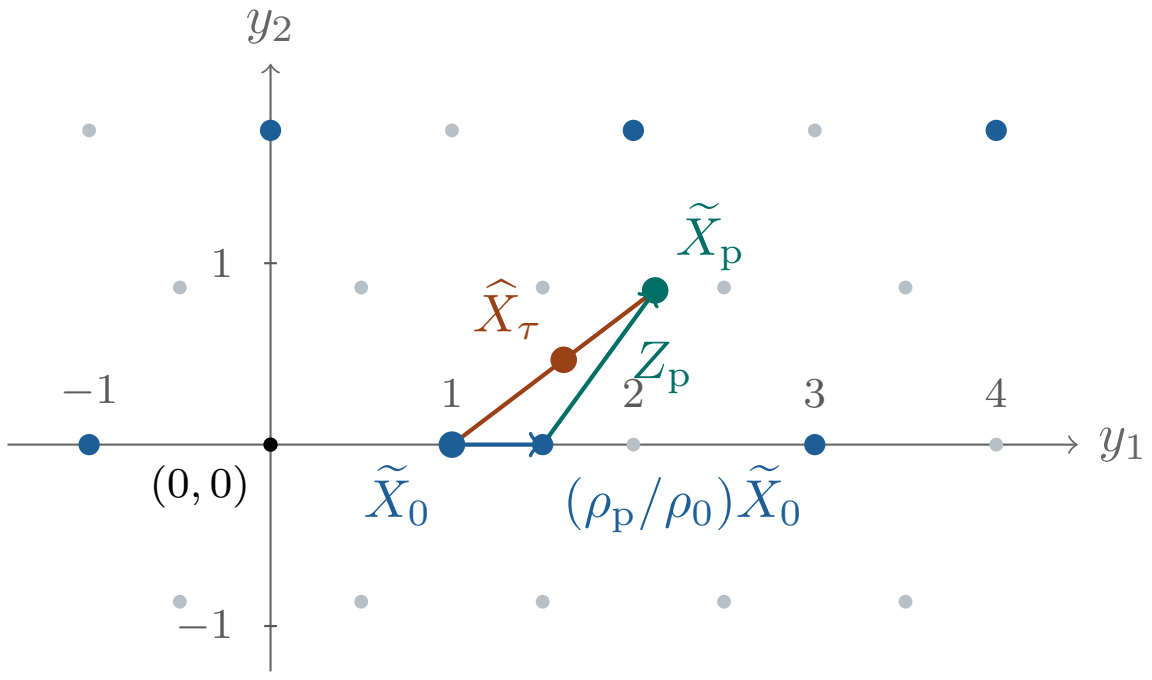
\begin{figure}[!tb]
\centering
\begin{tikzpicture}[x=1.20cm,y=1.20cm,font=\small]
 \definecolor{cosetblue}{RGB}{30,94,150}
 \definecolor{softgray}{RGB}{159,169,181}
 \definecolor{noisegreen}{RGB}{0,111,101}
 \definecolor{interp}{RGB}{154,65,24}
 \coordinate (O) at (0,0);
 \coordinate (L) at (1,0);
 \coordinate (S) at (1.5,0);
 \coordinate (T) at (2.12,0.85);
 \coordinate (Xhat) at (1.616,0.4675);
 \draw[->,black!60] (-1.45,0) -- (4.45,0) node[right] {$y_1$};
 \draw[->,black!60] (0,-1.25) -- (0,2.10) node[above] {$y_2$};
 \foreach \t in {-1,1,2,3,4}
   \draw[black!65] (\t,-0.035) -- (\t,0.035)
     node[above=2pt,font=\scriptsize] {$\t$};
 \foreach \t in {-1,1}
   \draw[black!65] (0.035,\t) -- (-0.035,\t)
   node[left=2pt,font=\scriptsize] {$\t$};
 \begin{scope}
  \clip (-1.18,-1) rectangle (4.18,1.85);
  \foreach \i in {-3,...,4}{
   \foreach \k in {-1,...,2}{
    \fill[softgray!75] ({\i+0.5*\k},{0.8660254*\k})
         circle[radius=1.3pt];
   }
  }
  \foreach \i in {-2,...,2}{
   \foreach \k in {-2,...,2}{
    \fill[cosetblue] ({1+2*\i+\k},{1.7320508*\k})
         circle[radius=2pt];
   }
  }
 \end{scope}
 \draw[->,cosetblue,thick] (L) -- (S);
 \draw[->,noisegreen,thick] (S) -- node[right=2pt] {$Z_{\rm p}$} (T);
 \draw[interp,thick] (L) -- (T);
 \fill (O) circle[radius=1.35pt] node[below left,font=\scriptsize] {$(0,0)$};
 \fill[cosetblue] (L) circle[radius=2.5pt] node[below left] {$\widetilde X_0$};
 \fill[cosetblue] (S) circle[radius=2pt] node[below right] {$(\rho_{\rm p}/\rho_0)\widetilde X_0$};
 \fill[noisegreen] (T) circle[radius=2.5pt] node[above right] {$\widetilde X_{\rm p}$};
 \fill[interp] (Xhat) circle[radius=2.5pt] node[above left] {$\widehat X_\tau$};
\end{tikzpicture}
\caption{Decoding the draw in Figure~\ref{fig:a2-encoding}, assuming it passes
the cutoff. From $J=2$ and $W=(0,0)$ the decoder recovers
$\widetilde X_0=e_1=(1,0)$. Scaling by $\rho_{\rm p}/\rho_0=1.5$ and adding
the noise realization $Z_{\rm p}=(0.62,0.85)$ gives $\widetilde X_{\rm p}$.
The marked output corresponds to $\tau=0.55$.}
\label{fig:a2-decoding}
\end{figure}
Given the compressed index $M$ and the shared coset indices, the
decoder recovers the label sequence from the corresponding list.
On receipt of the exception index, it sets every inner label to
$\star$. It then applies the following reconstruction rule separately
to each constituent block, using that block's shift $u$, coset index
$J=j$, and recovered label $W$.

The distortion-oriented endpoint is
\begin{align}
 \widetilde X_0
 &=
 \begin{cases}
   u+b_j+G_cz, & W=z,\\
   0,         & W=\star.
 \end{cases}
 \label{eq:clip}
\end{align}
Following the Gaussian endpoint coupling in Section~\ref{sec:translatingGaussian}, the decoder
forms 
\begin{align}
 \widetilde X_{\rm p}
 &=\frac{\rho_{\rm p}}{\rho_0}\widetilde X_0+Z_{\rm p},
 \qquad
 Z_{\rm p}\sim\mathcal N\!\left(
     0,\sigma^2(1-\rho_{\rm p}^2)I_d\right).
 \label{eq:endpoint}
\end{align}
The decoder draws fresh Gaussian noise independently for each constituent block, independently of the source, the shared indices, and all encoder randomness. When $W=\star$, choose $\widetilde X_{\rm p}=Z_{\rm p}$. Figure~\ref{fig:a2-decoding}
illustrates the recovery and formation of the two endpoints.

For a target perception level $P\ge0$, choose the interpolation
coefficient using the Gaussian benchmark displacement
$P_0(R,C)$ from Section~\ref{sec:gaussian-rdp}:
\begin{align}
 \tau(P)
 &=\left[1-\sqrt{\frac{P}{P_0(R,C)}}\right]_+.
 \label{eq:scheme-tau}
\end{align}
The decoder outputs
\begin{align}
 \widehat X_\tau
 &=(1-\tau(P))\widetilde X_0+\tau(P)\widetilde X_{\rm p}.
 \label{eq:scheme-interpolation}
\end{align}
The same coefficient is used for every constituent block, and the
outputs are concatenated into the final $N$-dimensional reconstruction.

At finite blocklength, the implemented endpoints approximate the
Gaussian coupling, so their distortion, displacement, and perception
error can differ from the Gaussian reference. Section~\ref{sec:main} shows that
these discrepancies vanish along the code sequence and that
\eqref{eq:scheme-tau} achieves the optimal asymptotic tradeoff.

\section{Performance Analysis}\label{sec:main}

The lattice code constructed in the previous section is asymptotically optimal, as made precise in the following theorem. 
\begin{theorem}\label{thm:main}
Let the source be i.i.d.\ Gaussian with variance $\sigma^2>0$.
For $R>0$, $0\le C<\infty$, and $P\ge0$, the lattice sampling construction admits a sequence of fixed-length codes with
total blocklength $N=kmd$, communication rate at most $R+o(1)$,
and common-randomness rate at most $C+o(1)$. Their reconstructions satisfy
\begin{align}
 \limsup_{N\to\infty}\mathbb E\|X^N-\widehat X^N\|^2
 &\le D_0(R)+\bigl[\sqrt{P_0(R,C)}-\sqrt P\bigr]_+^2,
 \label{eq:target}\\
 \limsup_{N\to\infty} W_2^2(P_{X^N},P_{\widehat X^N})&\le P .
\end{align}
\end{theorem}

If exact perception is required at each blocklength, the decoder can transport \(\widetilde X_{\rm p}\) to the source law before interpolation. The normalized mean-squared displacement of this correction is \(o(1)\). Applying the interpolation with the corrected endpoint gives the finite-block perception guarantee at the same communication rate and the same limiting distortion. In the rest of the section, we prove this theorem. 

\subsection{Coarse-Lattice Sampling vs. the Gaussian Source Coupling}
\label{sec:Gaussiancoupling}

We consider two joint distributions for one block of $d$ source samples, which need to be sufficiently close for the lattice code to perform optimally. The first is the Gaussian reference distribution of $(X,U,J,Y)$, while the second
is the distribution of $(X,U,J,L)$ induced by the inner lattice encoder,
averaged over the shift used in the analysis. Here $L$ denotes the
sampled lattice point before the cutoff is applied.

\paragraph{Gaussian reference distribution $\mathsf Q$.}
Draw $(X,Y)$ from the Gaussian block coupling of
Section~\ref{sec:translatingGaussian}. By \eqref{eq:gaussian-encoder-conditional},
its joint density is
\[
    q_{X,Y}(x,y)=f_\sigma(x)f_{t_c}(y-\rho_0^2x).
\]
To compare it with the lattice encoder, decompose $Y$ using the same nested
lattices. Define $U:=Y\bmod\Lambda_f$ and let $J$ be the unique
index such that $Y-U\in b_J+\Lambda_c$. We denote the resulting
joint distribution of $(X,U,J,Y)$ by $\mathsf Q$. Summing their Gaussian density contributions, over $y=u+b_j+\lambda$ for $\lambda\in \Lambda_c$, gives
\begin{align}
    q_{X,U,J}(x,u,j)
    &= f_\sigma(x)\sum_{\lambda\in\Lambda_c}
       f_{t_c}(u+b_j+\lambda-\rho_0^2x) \nonumber\\
    &= f_\sigma(x)f_{t_c,\Lambda_c}(u+b_j-\rho_0^2x).
    \label{eq:qbasegenerative}
\end{align}
This is a density with respect to Lebesgue measure in $(x,u)$ and
counting measure in $j$.

\paragraph{Lattice-code distribution $\mathsf P$.}
Draw $X\sim\mathcal N(0,\sigma^2 I_d)$, $U$ uniformly on
$F_{\Lambda_f}$, and $J$ uniformly on $\{1,\ldots,K\}$,
independently. Let $\mathsf P$ denote this distribution where
the shift $U$ is random. Conditional on $U=u$, the sampling rule under $\mathsf P$ is exactly
\eqref{eq:encoder} with shift $u$. Under this distribution, the joint density of $(X,U,J)$ is
\begin{align}
    p_{X,U,J}(x,u,j)=\frac{f_\sigma(x)}{K V_f}
                     =\frac{f_\sigma(x)}{V_c}.
\end{align}

\paragraph{Comparison of the two distributions.}

Once $(X,U,J)=(x,u,j)$ is specified, the two conditional distributions $\mathsf Q(Y|X,U,J)$ and $\mathsf P(L|X,U,J)$ are identical. Indeed, for each
$\lambda\in\Lambda_c$, dividing its contribution in \eqref{eq:qbasegenerative}
by the sum over the coset gives
\begin{align*}
    \mathsf Q(Y=u+b_j+\lambda\mid X=x,U=u,J=j)
    &=\frac{f_{t_c}(u+b_j+\lambda-\rho_0^2x)}
            {f_{t_c,\Lambda_c}(u+b_j-\rho_0^2x)}\\
    &=\mathsf P(L=u+b_j+\lambda\mid X=x,U=u,J=j).
\end{align*}
Consequently, the total variation distance between the two joint
distributions is the same as that between their $(X,U,J)$ marginals. Substituting
the two densities yields
\begin{align}
  2\TV(\mathsf P_{X,U,J,L},\mathsf Q_{X,U,J,Y})
  &=\int_{\mathbb R^d} f_\sigma(x)
    \sum_{j=1}^K\int_{F_{\Lambda_f}}
    \left|\frac{1}{V_c}
      -f_{t_c,\Lambda_c}(u+b_j-\rho_0^2x)\right|\,du\,dx
    \nonumber\\
  &=\int_{\mathbb R^d} \varepsilon^1_{\Lambda_c}(t_c) f_\sigma(x)
    \,dx=\varepsilon^1_{\Lambda_c}(t_c),
  \label{eq:tvexact}
\end{align}
where the second equality relies on the fact that the sets $b_j+F_{\Lambda_f}$, $j=1,2,\ldots,K$, together form
a fundamental region of $\Lambda_c$. (\ref{eq:tvexact}) implies that the approximation error comes entirely from the choice of coset:
given $X=x$, the Gaussian reference induces a residue density on
the coarse fundamental region, whereas the shift-averaged encoder
chooses that residue uniformly. Coarse-lattice flatness at $t_c$
controls precisely this discrepancy.

\subsection{Distortion of the Inner Lattice Code}

We show that the inner decoder attains the Gaussian distortion $D_0(R)$
and endpoint displacement $P_0(R,C)$ up to $o(1)$. We assume the inner
label $W$ is available to the decoder and average over the analysis
shift $U$ under $\mathsf P$. All limits in this subsection are taken
as $d\to\infty$ with $R,C,B$, and $\eta$ fixed.

By \eqref{eq:clip}, $\widetilde X_0=L\mathbf 1_{\{\|L\|_2\le B\sqrt d\}}$.
Apply the same cutoff to the Gaussian reference and write
$Y_B=Y\mathbf 1_{\{\|Y\|_2\le B\sqrt d\}}$. For each $x$, the
fundamental-region integral in \eqref{eq:tvexact} equals
$\varepsilon^1_{\Lambda_c}(t_c)$. Hence, projecting onto the
reconstruction and applying the cutoff gives
\begin{align}
 \TV\left(
   \mathsf P_{\widetilde X_0\mid X=x},
   \mathsf Q_{Y_B\mid X=x}
 \right)\leq \TV\left(
   \mathsf P_{L\mid X=x},
   \mathsf Q_{Y\mid X=x}
 \right) \le \frac12\varepsilon^1_{\Lambda_c}(t_c).
\end{align}
For a function taking values in $[a,b]$, its expectations under
two distributions differ by at most $(b-a)$ times their total variation
distance. On the cutoff ball, $\|y\|^2\in[0,B^2]$ and
$|\langle x,y\rangle|\le B\|x\|$. Applying this bound conditionally
on $X=x$ and averaging over the common source distribution yields
\begin{align*}
 \left|\mathbb E_{\mathsf P}\|\widetilde X_0\|^2
       -\mathbb E_{\mathsf Q}\|Y_B\|^2\right|
 &\le \tfrac12 B^2\varepsilon^1_{\Lambda_c}(t_c),\\
 \left|\mathbb E_{\mathsf P}\langle X,\widetilde X_0\rangle
       -\mathbb E_{\mathsf Q}\langle X,Y_B\rangle\right|
 &\le B\sigma\,\varepsilon^1_{\Lambda_c}(t_c),
\end{align*}
where in the second inequality we have used $-B\|x\|\leq \langle x,\widetilde X_0\rangle\le B\|x\|$ and $\mathbb E\|X\|\le(\mathbb E\|X\|^2)^{1/2}=\sigma$. 
Both differences therefore vanish as $d\to\infty$.

The preceding bounds compare the lattice reconstruction $\widetilde X_0$
with the clipped reference reconstruction $Y_B$. To compare it with
$Y$, we quantify the contribution from the event
$\{\|Y\|_2>B\sqrt d\}$. For the squared
reconstruction norm, the difference is
\[
 \mathbb E_{\mathsf Q}\|Y\|^2-\mathbb E_{\mathsf Q}\|Y_B\|^2
 =\mathbb E_{\mathsf Q}\!\left[
     \|Y\|^2\mathbf 1_{\{\|Y\|_2>B\sqrt d\}}\right].
\]
For the source--reconstruction inner product, we can bound the difference as follows
\begin{align}
 \mathbb E_{\mathsf Q}\langle X,Y\rangle
 -\mathbb E_{\mathsf Q}\langle X,Y_B\rangle
 &=\mathbb E_{\mathsf Q}\left[\mathbb E_{\mathsf Q}[\langle X,Y-Y_B\rangle\mid Y]\right]\\
 &=\mathbb E_{\mathsf Q}[\langle \mathbb E[X\mid Y],Y-Y_B\rangle]\\
 &=\mathbb E_{\mathsf Q}\langle Y,Y-Y_B\rangle \\
 &=\mathbb E_{\mathsf Q}\!\left[
     \|Y\|^2\mathbf 1_{\{\|Y\|_2>B\sqrt d\}}\right],
\end{align}
where the last equality is because $Y$ and $Y_B$ differ only when the event $\{\|Y\|_2>B\sqrt d\}$ occurs, for which $Y_B=0$. 
This tail contribution is $o(1)$ by applying Cauchy--Schwarz, since $\mathbb E_{\mathsf Q}\|Y\|^4$ is uniformly bounded (in $d$) and
$\mathsf Q\{\|Y\|_2>B\sqrt d\}\to0$ for $B>\sigma\rho_0$.
Combining these identities with the preceding bounds for $Y_B$ gives
\begin{align}
 \mathbb E_{\mathsf P}\|\widetilde X_0\|^2
 &=\mathbb E_{\mathsf Q}\|Y\|^2+o(1)
   =\sigma^2\rho_0^2+o(1), \label{eq:mom1}\\
 \mathbb E_{\mathsf P}\langle X,\widetilde X_0\rangle
 &=\mathbb E_{\mathsf Q}\langle X,Y\rangle+o(1)
   =\sigma^2\rho_0^2+o(1). \label{eq:mom2}
\end{align}
Expanding the squared distortion now gives
\begin{equation}
 \mathbb E_{\mathsf P}\|X-\widetilde X_0\|^2
 =\mathbb E_{\mathsf Q}\|X-Y\|^2+o(1)
 =D_0(R)+o(1).
 \label{eq:distanchor}
\end{equation}

For the perception-oriented endpoint, \eqref{eq:endpoint} and the
independence of the zero-mean decoder noise give
\begin{align}
 \mathbb E_{\mathsf P}\|\widetilde X_{\rm p}-\widetilde X_0\|^2
 &=\left(\frac{\rho_{\rm p}}{\rho_0}-1\right)^2
   \mathbb E_{\mathsf P}\|\widetilde X_0\|^2
   +\sigma^2(1-\rho_{\rm p}^2)
   =P_0(R,C)+o(1), \label{eq:displacement}\\
 \mathbb E_{\mathsf P}\langle X-\widetilde X_0,
                   \widetilde X_{\rm p}-\widetilde X_0\rangle
 &=\left(\frac{\rho_{\rm p}}{\rho_0}-1\right)
   \mathbb E_{\mathsf P}\langle X-\widetilde X_0,\widetilde X_0\rangle
   =o(1). \label{eq:cross}
\end{align}
The cross term (\ref{eq:cross}) vanishes because the two moments in
\eqref{eq:mom1} and \eqref{eq:mom2} have the same limit; this relation will be useful 
when we analyze the distortion performance of the interpolation between the two endpoints in the sequel.

\subsection{Shift-Averaged Entropy of the Inner Code}

Consider the outer code of Section~\ref{sec:encoder} with a fixed shift schedule
$u_1,\ldots,u_m$ known to both the encoder and the decoder. In one use
of the schedule, the $m$ constituent blocks are independent, so
\begin{align}
 H(W_1,\ldots,W_m\mid J_1,\ldots,J_m)
 &=\sum_{i=1}^m H_{\mathsf P}(W\mid J,U=u_i),
\end{align}
where each term on the right is computed under the inner-code law
$\mathsf P$ at the specified shift. Repeating the schedule $k$ times
gives $k$ independent and identically distributed groups of $m$ blocks.
Since the decoder knows the coset indices, conditional lossless source
coding achieves any fixed-length rate strictly above
\begin{align}
 \frac{1}{md}\sum_{i=1}^m H_{\mathsf P}(W\mid J,U=u_i)
\end{align}
bits per source sample, with decoding error probability tending to zero
as $k\to\infty$ for fixed $d$ and $m$. Now consider candidate schedules
whose shifts $U_1,\ldots,U_m$ are drawn independently and uniformly
from $F_{\Lambda_f}$. Averaging the preceding expression over these
schedules gives $H_{\mathsf P}(W\mid J,U)/d$. We first bound this
quantity. We later select a deterministic schedule that meets the rate,
distortion, and perception bounds.

For each fixed shift $u$ and coset index $j$, write $p_{u,j}(w)$ for
the actual conditional probability $\mathsf P\{W=w\mid U=u,J=j\}$.
To bound the entropy of this law, choose the comparison probabilities
\begin{align}
 \pi_{u,j}(\star)&=\frac{1}{Z(u,j)}, \qquad
 \pi_{u,j}(z)=\frac{V_c f_{\sigma\rho_0}(\ell)}{Z(u,j)},
 \qquad \ell=u+b_j+G_cz,\quad \|\ell\|_2\le B\sqrt d.
\end{align}
Here the marginal density $f_{\sigma\rho_0}$ of the Gaussian reference
$Y$ supplies the weights of the retained labels. By nonnegativity of
relative entropy,
\begin{align}
 H_{\mathsf P}(W\mid U=u,J=j)
 &=-\sum_w p_{u,j}(w)\log_2 p_{u,j}(w) \nonumber\\
 &\le -\sum_w p_{u,j}(w)\log_2\pi_{u,j}(w).
\end{align}
Averaging over $(U,J)$ under $\mathsf P$ gives
\begin{align}
 H_{\mathsf P}(W\mid J,U)
 &\le \mathbb E_{\mathsf P}[-\log_2\pi_{U,J}(W)].
\end{align}

We first bound the contribution of the normalizing constant.
Extending the sum from the retained points to the entire coset gives
\begin{align}
 Z(u,j)
 &=1+\sum_{\substack{\ell\in u+b_j+\Lambda_c\\
                      \|\ell\|_2\le B\sqrt d}}
       V_c f_{\sigma\rho_0}(\ell)
 \le 1+V_c f_{\sigma\rho_0,\Lambda_c}(u+b_j).
\end{align}
Under $\mathsf P$, $U$ and $J$ are independent and uniform. Since
$K V_f=V_c$ and the regions $F_{\Lambda_f}+b_j$ together form a
fundamental region of $\Lambda_c$, we have
\begin{align}
 \mathbb E_{\mathsf P}
   [V_c f_{\sigma\rho_0,\Lambda_c}(U+b_J)]
 &=\sum_{j=1}^K\int_{F_{\Lambda_f}}
       f_{\sigma\rho_0,\Lambda_c}(u+b_j)\,du
 =1.
\end{align}
Thus $\mathbb E_{\mathsf P}[Z(U,J)]\le 2$, and Jensen's inequality gives
\begin{align}
 \mathbb E_{\mathsf P}[\log_2 Z(U,J)]
 &\le \log_2\mathbb E_{\mathsf P}[Z(U,J)]\le 1.
\end{align}

To evaluate the cross-entropy, consider the two possible encoder
outcomes. If $W=\star$, its comparison probability is $1/Z(U,J)$.
If the sampled point $L$ is retained, its label has comparison
probability $V_c f_{\sigma\rho_0}(L)/Z(U,J)$. Thus
\begin{align}
 -\log_2\pi_{U,J}(W)
 &=\log_2 Z(U,J)
   +\mathbf 1_{\{W\ne\star\}}
      \bigl[-\log_2(V_c f_{\sigma\rho_0}(L))\bigr].
\end{align}
Expanding the Gaussian density gives
\begin{align}
 -\log_2(V_c f_{\sigma\rho_0}(L))
 &=\frac d2\log_2(2\pi\sigma^2\rho_0^2)-\log_2 V_c
   +\frac{\|L\|_2^2}{2\sigma^2\rho_0^2}\log_2 e.
\end{align}
When we take expectations, the constant term is multiplied by
$\mathsf P\{W\ne\star\}$. For the quadratic term, the decoder rule
gives the exact identity
$\mathbf 1_{\{W\ne\star\}}\|L\|_2^2
=\|\widetilde X_0\|_2^2=d\|\widetilde X_0\|^2$.
Using $\mathbb E_{\mathsf P}[\log_2 Z(U,J)]\le 1$, we obtain
\begin{align}
 H_{\mathsf P}(W\mid J,U)
 &\le 1
 +\mathsf P\{W\ne\star\}
    \left(\frac d2\log_2(2\pi\sigma^2\rho_0^2)-\log_2 V_c\right)
 +\frac{d\,\mathbb E_{\mathsf P}\|\widetilde X_0\|^2}
        {2\sigma^2\rho_0^2}\log_2 e.
 \label{eq:entropybound}
\end{align}

It remains to evaluate the retention probability and the expected
squared reconstruction norm. For the retention probability,
\eqref{eq:tvexact} gives
\begin{align}
 \left|\mathsf P\{W\ne\star\}
       -\mathsf Q\{\|Y\|_2\le B\sqrt d\}\right|
 &\le \tfrac12\varepsilon^1_{\Lambda_c}(t_c).
\end{align}
The Gaussian probability tends to one because $B>\sigma\rho_0$,
and the flatness factor tends to zero by Lemma~\ref{lem:exist}.
Thus $\mathsf P\{W\ne\star\}=1-o(1)$. For the quadratic term,
\eqref{eq:mom1} gives
$\mathbb E_{\mathsf P}\|\widetilde X_0\|^2
=\sigma^2\rho_0^2+o(1)$.

By \eqref{eq:volc}, $d^{-1}\log_2 V_c$ is bounded. Hence, after
dividing \eqref{eq:entropybound} by $d$, replacing the retention
probability by one changes the bound by $o(1)$. The quadratic term
contributes $\tfrac12\log_2 e+o(1)$ bits per source sample. Combining
the terms gives
\begin{align}
 \frac1d H_{\mathsf P}(W\mid J,U)
 &\le \frac12\log_2(2\pi e\sigma^2\rho_0^2)
       -\frac1d\log_2 V_c+o(1) \nonumber\\
 &=\frac12\log_2\frac{\sigma^2\rho_0^2}{t_c^2}+\eta+o(1)
 =R+\eta+o(1),
 \label{eq:rate}
\end{align}
where we used \eqref{eq:volc} and
$t_c^2=\sigma^2\rho_0^2\,2^{-2R}$. 

\subsection{Shift-Averaged Conditional Perception}

Under the Gaussian reference distribution $\mathsf Q$, form the endpoint
$X_{\rm p}=(\rho_{\rm p}/\rho_0)Y+Z_{\rm p}$, so that
$X_{\rm p}\sim\mathcal N(0,\sigma^2 I_d)$. Recall that under this
distribution, $U=Y\bmod\Lambda_f$. By \eqref{eq:gaussian-perception-conditional},
given $X_{\rm p}=x_{\rm p}$, the conditional density of $Y$ is
$f_{t_f}(y-\rho_0\rho_{\rm p}x_{\rm p})$. Summing over the points
of $u+\Lambda_f$ gives the conditional density of the residue:
\begin{align}
 q_{U\mid X_{\rm p}}(u\mid x_{\rm p})
 &=\sum_{\lambda\in\Lambda_f}
    f_{t_f}(u+\lambda-\rho_0\rho_{\rm p}x_{\rm p})
 =f_{t_f,\Lambda_f}(u-\rho_0\rho_{\rm p}x_{\rm p}),
 \qquad u\in F_{\Lambda_f}.
\end{align}
By periodicity, the integral over $F_{\Lambda_f}$ of the absolute
difference between this density and $1/V_f$ equals
$\varepsilon^1_{\Lambda_f}(t_f)$ for every $x_{\rm p}$.
Averaging over $X_{\rm p}$ therefore gives
\begin{align}
 \TV\!\left(\mathsf Q_{U,X_{\rm p}},
     \Unif(F_{\Lambda_f})\otimes\mathcal N(0,\sigma^2 I_d)\right)
 &=\tfrac12\varepsilon^1_{\Lambda_f}(t_f).
 \label{eq:fineidentity}
\end{align}
Thus fine-lattice flatness at the conditional scale $t_f$ controls
how closely the reference shift and endpoint approximate an
independent uniform shift and Gaussian endpoint.

We next transfer this estimate to the lattice decoder. Apply the
same operation to the sampled point $L$ under $\mathsf P$ and to
$Y$ under $\mathsf Q$: keep $U$, apply the cutoff, multiply the
result by $\rho_{\rm p}/\rho_0$, and add independent noise $Z_{\rm p}$. Under $\mathsf P$ this gives the implemented
endpoint $\widetilde X_{\rm p}$. Under $\mathsf Q$ it gives
$(\rho_{\rm p}/\rho_0)Y_B+Z_{\rm p}$, where $Y_B$ is the clipped
reference reconstruction from Section~5.2. Total variation cannot
increase under this common operation. Moreover, using the same
$Z_{\rm p}$ for the clipped and unclipped reference endpoints makes
them agree whenever $\|Y\|_2\le B\sqrt d$. 

Under $\mathsf Q$, define the clipped reference endpoint
$X_{{\rm p},B}=(\rho_{\rm p}/\rho_0)Y_B+Z_{\rm p}$ using the same
noise draw as in $X_{\rm p}=(\rho_{\rm p}/\rho_0)Y+Z_{\rm p}$.
Inserting first the clipped and then the unclipped reference law
gives
\begin{align}
 &\TV\!\left(\mathsf P_{U,\widetilde X_{\rm p}},
       \Unif(F_{\Lambda_f})\otimes\mathcal N(0,\sigma^2 I_d)\right)
 \nonumber\\
 &\quad\le
   \TV\!\left(\mathsf P_{U,\widetilde X_{\rm p}},
              \mathsf Q_{U,X_{{\rm p},B}}\right)
   +\TV\!\left(\mathsf Q_{U,X_{{\rm p},B}},
               \mathsf Q_{U,X_{\rm p}}\right)
 \nonumber\\
 &\qquad\quad
   +\TV\!\left(\mathsf Q_{U,X_{\rm p}},
       \Unif(F_{\Lambda_f})\otimes\mathcal N(0,\sigma^2 I_d)\right)
 \nonumber\\
 &\quad\le
   \tfrac12\varepsilon^1_{\Lambda_c}(t_c)
   +\mathsf Q\{\|Y\|_2>B\sqrt d\}
   +\tfrac12\varepsilon^1_{\Lambda_f}(t_f)
   =o(1).
 \label{eq:perctv}
\end{align}
For the first term, apply the same decoder operation to $L$ under
$\mathsf P$ and to $Y$ under $\mathsf Q$: retain $U$, clip the
point, scale it by $\rho_{\rm p}/\rho_0$, and add independent
Gaussian noise. Total variation can only decrease under this
operation, so \eqref{eq:tvexact} bounds the first term.
For the second term, $Y_B=Y$ whenever $\|Y\|_2\le B\sqrt d$.
Since the two reference endpoints use the same noise draw, the
pairs $(U,X_{{\rm p},B})$ and $(U,X_{\rm p})$ agree on this event.
Their total variation distance is therefore at most the Gaussian
overflow probability. The third term equals
$\tfrac12\varepsilon^1_{\Lambda_f}(t_f)$ by \eqref{eq:fineidentity}.

The two joint distributions in \eqref{eq:perctv} have the same uniform
marginal on $U$. Their total variation distance therefore equals
the average, over the shift, of the conditional total variation
distances:
\begin{align}
 \mathbb E_U\,\TV\!\left(
     \mathsf P_{\widetilde X_{\rm p}\mid U},
     \mathcal N(0,\sigma^2 I_d)\right)
 &=\TV\!\left(\mathsf P_{U,\widetilde X_{\rm p}},
     \Unif(F_{\Lambda_f})\otimes\mathcal N(0,\sigma^2 I_d)\right)
 =o(1).
\end{align}

Fix a shift $u$ and take a maximal coupling $(A,G)$ with
$A\sim\mathsf P_{\widetilde X_{\rm p}\mid U=u}$ and
$G\sim\mathcal N(0,\sigma^2 I_d)$. Under this coupling,
\begin{align}
 \Pr\{A\ne G\}
 &=\TV\!\left(\mathsf P_{\widetilde X_{\rm p}\mid U=u},
              \mathcal N(0,\sigma^2 I_d)\right).
\end{align}
The cost of this coupling bounds the normalized squared Wasserstein
distance from above. Since the cost vanishes when $A=G$,
Cauchy--Schwarz gives
\begin{align}
 W_2^2\!\left(\mathsf P_{\widetilde X_{\rm p}\mid U=u},
              \mathcal N(0,\sigma^2 I_d)\right)
 &\le \mathbb E\|A-G\|^2 \nonumber\\
 &\le 2\,\mathbb E\!\left[
     \bigl(\|A\|^2+\|G\|^2\bigr)\mathbf 1_{\{A\ne G\}}\right]
     \nonumber\\
 &\le 2\left[
     \bigl(\mathbb E\|A\|^4\bigr)^{1/2}
     +\bigl(\mathbb E\|G\|^4\bigr)^{1/2}
     \right]\sqrt{\Pr\{A\ne G\}}\\
     &=2\left[
     \bigl(\mathbb E\|A\|^4\bigr)^{1/2}
     +\bigl(\mathbb E\|G\|^4\bigr)^{1/2}
     \right]\sqrt{\TV\!\left(\mathsf P_{\widetilde X_{\rm p}\mid U=u},
              \mathcal{N}(0,\sigma^2 I_d)\right)}.
 \label{eq:tvw2}
\end{align}
To bound the two fourth moments uniformly, recall that at every
shift $u$ the decoder forms
$\widetilde X_{\rm p}=(\rho_{\rm p}/\rho_0)\widetilde X_0+Z_{\rm p}$
with $\|\widetilde X_0\|\le B$. Minkowski's inequality gives
\begin{align}
 \bigl(\mathbb E\|A\|^4\bigr)^{1/4}
 &\le \frac{\rho_{\rm p}}{\rho_0}B
      +\sigma\sqrt{1-\rho_{\rm p}^2}\,(1+2/d)^{1/4}.
\end{align}
Also, $\bigl(\mathbb E\|G\|^4\bigr)^{1/2}
=\sigma^2(1+2/d)^{1/2}$. Squaring the bound for $A$ and using
$1+2/d\le 3$, we obtain
\begin{align}
 \bigl(\mathbb E\|A\|^4\bigr)^{1/2}
 +\bigl(\mathbb E\|G\|^4\bigr)^{1/2}
 &\le
 \left(\frac{\rho_{\rm p}}{\rho_0}B
       +3^{1/4}\sigma\sqrt{1-\rho_{\rm p}^2}\right)^2
 +\sqrt{3}\,\sigma^2:=C_B.
\end{align}
This bound holds for every shift $u$ and every $d\ge 1$.

Averaging over $U$ and applying Jensen's
inequality to the square root in (\ref{eq:tvw2}) gives
\begin{align}
 \mathbb E_U\,W_2^2\!\left(
     \mathsf P_{\widetilde X_{\rm p}\mid U},
     \mathcal{N}(0,\sigma^2 I_d)
     \right)
 &\le 2C_B\sqrt{\mathbb E_U\,\TV\!\left(
     \mathsf P_{\widetilde X_{\rm p}\mid U},
     \mathcal N(0,\sigma^2 I_d)\right)}
 =o(1).
 \label{eq:w2avg}
\end{align}

\subsection{Derandomization and Outer Coding}
\label{sec:derandomization}

\paragraph{Selecting a deterministic shift schedule.}
The preceding bounds average over a uniform shift $U$. We now use
these bounds to select a deterministic schedule of shifts known to
both terminals. Fix the constituent dimension $d$, the volume slack
$\eta$, and an accuracy $\xi>0$. For each shift $u$, consider the
following five quantities for the inner-code:
\begin{align}
 &\frac1d H_{\mathsf P}(W\mid J,U=u), \qquad
   \mathbb E_{\mathsf P}\!\left[
      \|X-\widetilde X_0\|^2 \mid U=u\right], 
 \qquad\mathbb E_{\mathsf P}\!\left[
      \|\widetilde X_{\rm p}-\widetilde X_0\|^2 \mid U=u\right],\nonumber\\
 &  \mathbb E_{\mathsf P}\!\left[
      \langle X-\widetilde X_0,\widetilde X_{\rm p}-\widetilde X_0\rangle
      \mid U=u\right], \qquad W_2^2\!\left(\mathsf P_{\widetilde X_{\rm p}\mid U=u},
               \mathcal N(0,\sigma^2 I_d)\right). \nonumber
\end{align}
Their averages over $U$ are controlled by \eqref{eq:rate},
\eqref{eq:distanchor}--\eqref{eq:cross}, and \eqref{eq:w2avg}.

To select the schedule, draw $U_1,\ldots,U_m$ independently and
uniformly from $F_{\Lambda_f}$. Each of the five quantities is an
integrable function of the shift. By the law of large numbers, the
probability that all five empirical averages differ from their
respective shift averages by at most $\xi$ tends to one as
$m\to\infty$. For sufficiently large $m$, there is therefore a
realization $u_1,\ldots,u_m$ satisfying all five bounds. Fix this
realization as part of the code. Both terminals use $u_i$ on the
$i$th block of every repetition of the schedule, so specifying the
shifts requires no shared randomness during coding.

\paragraph{Performance with the selected schedule.}
Apply the inner code independently to the $m$ blocks. Under the
dimension-normalized squared norm and inner product, the distortion,
endpoint displacement, and cross term of the concatenated vectors
are exactly the arithmetic averages of the corresponding block
quantities.

For perception, independence gives a product law for the concatenated
endpoint. Taking the product of optimal couplings for the individual
blocks gives
\begin{align}
 &(W_2^{(md)})^2\!\left(
   \bigotimes_{i=1}^m \mathsf P_{\widetilde X_{\rm p}\mid U=u_i},
   \mathcal N(0,\sigma^2 I_{md})\right)
 \nonumber\le \frac1m\sum_{i=1}^m
   (W_2^{(d)})^2\!\left(\mathsf P_{\widetilde X_{\rm p}\mid U=u_i},
                \mathcal N(0,\sigma^2 I_d)\right).
\end{align}
The factor $1/m$ follows from normalizing the concatenated cost by
$md$ and each block cost by $d$. The right-hand side is precisely the
fifth empirical average used to select the schedule. Thus
\eqref{eq:w2avg} bounds the perception error of the selected code
up to the selection tolerance $\xi$. Repeating this schedule on
independent source blocks preserves the same bound, as well as the
three quadratic averages, before outer decoding.

The label pairs $(W_i,J_i)$ are independent within one use of the
schedule. Their laws may depend on $u_i$, so the conditional entropy
of the labels in one schedule is
\begin{align}
 h
 &:=H(W_1,\ldots,W_m\mid J_1,\ldots,J_m)
   =\sum_{i=1}^m H_{\mathsf P}(W\mid J,U=u_i).
\end{align}
Consequently, $h/(md)$ is the first empirical average used to select
the schedule. By \eqref{eq:rate},
\begin{align}
 \frac{h}{md}
 &\le \frac1d H_{\mathsf P}(W\mid J,U)+\xi
 \le R+\eta+o_d(1)+\xi.
\end{align}

\paragraph{Outer coding and the final blocklength.}
The outer encoder of Section~\ref{sec:encoder} operates on $k$
independent and identically distributed repetitions of the selected
schedule. For fixed $d,m$ and outer rate slack $\delta>0$, the total
blocklength is $N=kmd$, and the communication and shared-randomness
rates satisfy
\begin{align}
 \frac{\log_2|\mathcal M|}{N}
 &\le \frac{h}{md}+\delta+o_k(1), \qquad
 \frac{\log_2 K^{km}}{N}
 =\frac{\log_2 K}{d}=C+o_d(1).
\end{align}

The probability of the reserved outer index tends to zero as
$k\to\infty$ for the fixed schedule and slack $\delta$. To compare
the endpoints before and after outer decoding, use the same inner
encoder draws and the same decoder noise in both constructions.
The endpoints agree whenever the labels are recovered. On the
reserved index, the outer decoder sets all recovered lattice vectors
to zero. Since each inner distortion endpoint has normalized norm
at most $B$, the expected normalized squared change in the
concatenated distortion endpoint is at most $B^2$ times the
probability of the reserved index. For the perception endpoint,
using the same decoder noise multiplies this bound by
$(\rho_{\rm p}/\rho_0)^2$.

Both expected squared changes therefore vanish as $k\to\infty$.
The coupling bounds the Wasserstein distance between the perception
endpoint laws before and after outer decoding, so the triangle
inequality transfers the perception bound to the actual decoder.
Cauchy--Schwarz and the uniformly bounded normalized second moments
likewise show that outer decoding changes the distortion,
displacement, and cross term by $o_k(1)$.

In summary, for each fixed $\eta>0$, first take $d$ sufficiently large for the
inner-code bounds, then select a schedule with tolerance $\xi$ and
take $k$ sufficiently large for that schedule and outer slack
$\delta$. Choosing a sequence with $\eta,\xi,\delta\to0$ and with
the inner- and outer-code errors tending to zero gives the stated
rates. Writing $\widetilde X_0$ and $\widetilde X_{\rm p}$ for the
actual $N$-dimensional endpoints after outer decoding, we obtain
\begin{align}
 \mathbb E\|X^N-\widetilde X_0\|^2
 \to D_0(R), \quad
 \mathbb E\langle X^N-\widetilde X_0,
                 \widetilde X_{\rm p}-\widetilde X_0\rangle
 \to 0, \quad
 W_2^2\!\left(P_{\widetilde X_{\rm p}},
              \mathcal N(0,\sigma^2 I_N)\right)
 &\to 0.
 \label{eq:metricmeans}
\end{align}

\subsection{Interpolation and Completion of the Proof}

We now analyze the interpolation defined in Section~4.3. Throughout
this subsection, the endpoint symbols denote the actual
$N$-dimensional reconstructions after outer decoding, and the norm
and Wasserstein cost are normalized by $N$.

Expanding the squared distortion gives
\begin{align}
 \mathbb E\|X^N-\widehat X_\tau\|^2
 &=\mathbb E\|X^N-\widetilde X_0\|^2
   +\tau(P)^2
      \mathbb E\|\widetilde X_{\rm p}-\widetilde X_0\|^2
   -2\tau(P)\,
      \mathbb E\langle X^N-\widetilde X_0,
                       \widetilde X_{\rm p}-\widetilde X_0\rangle
   \nonumber\\
 &=D_0(R)+\tau(P)^2P_0(R,C)+o(1),
 \label{eq:interpolation-distortion}
\end{align}
where the last equality follows from \eqref{eq:metricmeans}.
Substituting \eqref{eq:scheme-tau} gives
\begin{align}
 \mathbb E\|X^N-\widehat X_\tau\|^2
 &=D_0(R)
   +\left[\sqrt{P_0(R,C)}-\sqrt P\right]_+^2
   +o(1).
\end{align}

For perception, the implemented coupling between the two endpoints
also couples $\widetilde X_{\rm p}$ and $\widehat X_\tau$. Therefore,
\begin{align}
 W_2(P_{\widetilde X_{\rm p}},P_{\widehat X_\tau})
 &\le (1-\tau(P))
      \sqrt{\mathbb E
         \|\widetilde X_{\rm p}-\widetilde X_0\|^2}.
\end{align}
Combining this with the triangle inequality yields
\begin{align}
 W_2(P_{X^N},P_{\widehat X_\tau})
 &\le W_2(P_{X^N},P_{\widetilde X_{\rm p}})
    +(1-\tau(P))
       \sqrt{\mathbb E
          \|\widetilde X_{\rm p}-\widetilde X_0\|^2}
 \nonumber\\
 &=(1-\tau(P))\sqrt{P_0(R,C)}+o(1)
 \nonumber\\
 &=\min\{\sqrt P,\sqrt{P_0(R,C)}\}+o(1).
\end{align}
Consequently,
\begin{align}
 \limsup_{N\to\infty}
 W_2^2(P_{X^N},P_{\widehat X_\tau})
 &\le P.
\end{align}
Together with \eqref{eq:interpolation-distortion} and the rate bounds
from Section~5.5, this proves the asymptotic claim.

\paragraph{Exact finite-block perception.}
If the perception constraint must hold at every selected blocklength,
the decoder can optimally couple $\widetilde X_{\rm p}$ to a corrected
endpoint $\widetilde X_{\rm p}'\sim\mathcal N(0,\sigma^2I_N)$.
It samples the correction conditional on $\widetilde X_{\rm p}$
using additional private randomness. By \eqref{eq:metricmeans},
\begin{align}
 \mathbb E\|\widetilde X_{\rm p}'-\widetilde X_{\rm p}\|^2
 &=W_2^2\!\left(P_{\widetilde X_{\rm p}},
               \mathcal N(0,\sigma^2I_N)\right)
 =o(1).
\end{align}
Cauchy--Schwarz and the bounded normalized second moments then
preserve the displacement and cross-term limits in
\eqref{eq:metricmeans}.

For the corrected interpolation, choose
\begin{align}
 \tau_N
 &=\left[
     1-\sqrt{\frac{P}{
       \mathbb E\|\widetilde X_{\rm p}'-\widetilde X_0\|^2}}
   \right]_+.
\end{align}
If the denominator is zero, set $\tau_N=0$. Since the corrected
endpoint has exactly the source distribution,
\begin{align}
 W_2^2\!\left(
   P_{X^N},
   P_{(1-\tau_N)\widetilde X_0+\tau_N\widetilde X_{\rm p}'}
 \right)
 &\le (1-\tau_N)^2
       \mathbb E\|\widetilde X_{\rm p}'-\widetilde X_0\|^2
 \le P.
\end{align}
The corrected displacement converges to $P_0(R,C)>0$, so
$\tau_N\to\tau(P)$. The distortion expansion therefore gives the
same limiting distortion. This correction changes only the decoder
and requires no additional communication or common randomness.

\subsection{Revisiting the Flatness Factors}
\label{sec:flatnessrevisit}

The preceding analysis uses the integrated flatness factor
$\varepsilon^1_\Lambda(t)$. To explain this choice, define the
pointwise flatness factor
\begin{align}
 \varepsilon^\infty_\Lambda(t)
 :=\sup_{u\in F_\Lambda}
       \left|V(\Lambda)f_{t,\Lambda}(u)-1\right|.
\end{align}
Pointwise flatness controls the periodized Gaussian density at every
residue. Our analysis instead requires integrated estimates.
Coarse-lattice flatness gives the total variation comparison in
\eqref{eq:tvexact}, while fine-lattice flatness controls the average
conditional endpoint error in \eqref{eq:fineidentity}.
Clipping and moment bounds then yield convergence of the quadratic
costs and the normalized Wasserstein distance. These estimates also
suffice to select the deterministic shift schedule.

The distinction matters at the lattice volumes required by the
rate bound. Evaluating the periodized Gaussian at the zero residue
gives
\begin{align}
 \varepsilon^\infty_\Lambda(t) 
 &\ge V(\Lambda)f_{t,\Lambda}(0)-1 \ge \frac{V(\Lambda)}{(2\pi t^2)^{d/2}}-1.
\end{align}
For either lattice in Lemma~\ref{lem:exist}, the prescribed volume
therefore implies, at its corresponding scale $t$,
\begin{align}
 \varepsilon^\infty_\Lambda(t)
 &\ge
 2^{d(\frac12\log_2 e-\eta+o(1))}-1.
\end{align}
Consequently, for any fixed
$0<\eta<\frac12\log_2 e$, pointwise flatness grows exponentially
along these lattice sequences. Integrated flatness can nevertheless
vanish at these volumes, as established by the
$L^1$-smoothing result of Luzzi et al. \cite{luzzi2023optimal}. 
These volumes are precisely what the entropy calculation requires:
the coarse-lattice per-coordinate log-volume approaches
$\frac12\log_2(2\pi e t_c^2)$ as the slack vanishes, yielding the rate
$R+o(1)$ in \eqref{eq:rate}. Thus integrated flatness provides
the distributional control needed by this construction at the
volumes needed for its rate guarantee.

The proposed construction does not reduce to the one proposed in \cite{lei2026optimal}  when $C=0$. 
Lei et al. \cite{lei2026optimal} employ nearest-neighbor lattice quantization
with a deterministic analysis transform, instead of the sampling-based procedure. As shown in
Section~\ref{sec:Gaussiancoupling}, this sampling rule agrees exactly with the conditional
law of the Gaussian reference given $(X,U,J)$, allowing integrated
flatness to control the discrepancy between the two joint distributions.
Extending this argument to nearest-neighbor encoding would require
new bounding techniques. In addition to the different coding mechanism, the zero-common-randomness analysis of Lei et al. \cite{lei2026optimal} invokes vanishing pointwise flatness at an effective Gaussian scale while
choosing the lattice volume near the corresponding Gaussian entropy
volume. These two requirements are incompatible, as the lower bound
above shows. Consequently, that argument does not establish the
claimed achievability result. Our analysis uses integrated flatness
at the required volumes, together with shift averaging, clipping,
and moment bounds to control the implemented reconstruction. A more detailed discussion can be found in Appendix \ref{app:pointwise-flatness}.

A related nested-lattice construction for a uniform unit-circle
source was studied in \cite{tian2026square}. There, the latent angular
source is uniform on a compact torus, and compatible wrapped
lattices give equal-probability quantization cells. Uniform selection
of a coarse-lattice coset makes the quantized point uniform over
the fine-lattice quotient; adding independent uniform fine-cell
noise then reproduces the source distribution exactly. Consequently,
the construction requires only a finite shared coset index, without
an auxiliary continuous shift to derandomize. The simplification
comes from uniformity together with exact periodic tiling. In the
present Gaussian construction, integrated flatness instead supplies
approximate distribution matching, and a deterministic shift
schedule converts the shift-averaged estimates into an operational
code.

\section{Conclusion}\label{sec:conclusion}
The proposed nested-lattice scheme attains the Gaussian Wasserstein RDP tradeoff with finite common randomness. The proof uses coarse-lattice posterior sampling, fine-lattice smoothing of the perception endpoint, and interpolation between two decoder reconstructions. Integrated $L^1$ flatness provides the needed distributional approximation at the Gaussian entropy volume, and moment control upgrades it to normalized Wasserstein convergence. Conditioning on the analysis shift before averaging is essential: it permits deterministic concatenation to remove that shift from the operational randomness budget. 
There are components in the construction that will incur high computational costs, more precisely, the sampling procedure in the encoder, the conditional entropy coding over long blocks, and the proper selection of a suitable shift schedule. Low-complexity replacements of these modules are desirable and call for further research.

Before posting the preprint, the author was made aware of a concurrent work by Likun Cai, Jun Chen, and Ashish Khisti \cite{cai2026perception}, who have resolved the same problem. Both works were obtained with AI assistance, but with different prompts and workflows. 

\section*{Disclosure of AI Assistance}

The author developed this work through an iterative, collaborative
process with AI assistants, including GPT-6 Astra and GPT-6.1 Sol, in exploring
technical ideas, developing arguments, and drafting and revising
the manuscript. In particular, GPT-6 Astra provided the key
methodological insight of combining stochastic lattice sampling
with integrated $L^1$ flatness, as an alternative to the
nearest-neighbor quantization approach analyzed using pointwise
$L^\infty$ flatness. This insight guided the construction and
analysis presented in the article. GPT-6 Astra also identified the issue in the construction and proof in Lei et al.'s previous work. 
The author verified all steps, refined the proof for better presentation and clarity, and drafted and revised the manuscript. 
The author takes full responsibility for the mathematical claims, interpretation of prior work, and
final content of the manuscript.

\appendix
\section{Polar Secrecy Lattices and KL Flatness}
\label{app:polar}

Liu et al. \cite[Definition~2, Theorem~2, and Remark~3]{liu2018secrecy} 
established the following smoothing result. 

\begin{theorem}[Secrecy-good polar lattices]
\label{thm:polar-secrecy-input}
For every $\tau>0$, there is a sequence of polar Construction-D
lattices $L_d(\tau)\subset\mathbb R^d$, with $d=2^s\to\infty$, such that
\begin{align}
 \frac1d\log_2V(L_d(\tau))
 &=\frac12\log_2(2\pi e\tau^2)+o(1),
 \label{pol:eq:entropyvol}\\
 C_{\rm mod}(L_d(\tau),\tau^2)&\longrightarrow0,
\end{align}
where $C_{\rm mod}$ is the total mod-lattice channel capacity in bits.
Consequently, its unnormalized KL flatness satisfies
\begin{align}
 \varepsilon^{\rm KL}_{L_d(\tau)}(\tau)
 &=(\ln2)C_{\rm mod}(L_d(\tau),\tau^2)\longrightarrow0.
 \label{pol:eq:identity}
\end{align}
\end{theorem}

Remark~3 in \cite{liu2018secrecy} proves the vanishing capacity and
the volume-to-noise limit $2\pi e$, and (18) in the same work gives the volume
calculation. Footnote~9 identifies mod-lattice capacity with KL
divergence from the uniform law. The factor $\ln2$ in
\eqref{pol:eq:identity} accounts for their use of bits and our use
of nats for KL divergence. 

\paragraph{Nested specialization.}
Apply this secrecy-lattice construction twice, at
\begin{align}
 \tau_c&=2^{-\eta}t_c,& \tau_f&=2^{-\eta}t_f,&
 \Lambda_{c,d}&=L_d(\tau_c),&
 \Lambda_{f,d}&=L_d(\tau_f).
\end{align}
Choose a common dyadic partition chain whose fine- and coarse-end
scalings satisfy the conditions of their Theorem~2 at both scales,
and use the same polar transform. At each level, the secrecy lattice
retains the complement of the information-poor set in their Eq.~(4).
Since $\tau_c\ge\tau_f$, Gaussian degradation enlarges that
information-poor set at $\tau_c$. The retained row sets, and hence
the resulting Construction-D lattices, therefore satisfy
\begin{align}
 \Lambda_{c,d}&\subseteq\Lambda_{f,d}.
\end{align}
Equation~\eqref{pol:eq:entropyvol} gives
\eqref{eq:volc}--\eqref{eq:volf}. Gaussian convolution modulo a
lattice preserves its uniform law, so data processing gives,
\begin{align}
 \varepsilon^{\rm KL}_{\Lambda_{c,d}}(t_c)
 \le\varepsilon^{\rm KL}_{L_d(\tau_c)}(\tau_c)\longrightarrow0,\quad \varepsilon^{\rm KL}_{\Lambda_{f,d}}(t_f)
 \le\varepsilon^{\rm KL}_{L_d(\tau_f)}(\tau_f)\longrightarrow0.
\end{align}
Inequality \eqref{eq:flat-relations} gives the required
$L^1$ flatness. This proves Lemma~\ref{lem:exist} for
the polar alternative.

\section{Pointwise Flatness and the Nearest-Neighbor Coding}
\label{app:pointwise-flatness}

This appendix expands the comparison in
Section~\ref{sec:flatnessrevisit}. We first describe the pointwise flatness blowing up effect, 
then apply it to the zero-common-randomness proof in
\cite[Appendix~D.3]{lei2026optimal}. 

\subsection{Blowing-up of $\epsilon^\infty_\Lambda(t)$}

For any full-rank lattice $\Lambda\subset\mathbb R^d$ and $t>0$,
evaluating the periodized density at the zero residue gives
\begin{align}
 \varepsilon^\infty_\Lambda(t)
 &\ge |V(\Lambda)f_{t,\Lambda}(0)-1| \nonumber\\
 &\ge V(\Lambda)f_{t,\Lambda}(0)-1 \nonumber\\
 &\ge V(\Lambda)f_t(0)-1
 =\frac{V(\Lambda)}{(2\pi t^2)^{d/2}}-1.
 \label{eq:pointwise-volume-lower-bound}
\end{align}
The supremum defining the flatness factor can be taken over all of
$\mathbb R^d$, by periodicity, so the argument applies to every
fundamental-region convention. This lower bound is also noted in
\cite[Remark~4]{luzzi2023optimal}.

It follows that a lattice sequence with
\begin{align}
 \liminf_{d\to\infty}\frac{V(\Lambda_d)^{2/d}}{t^2}>2\pi
\end{align}
has a pointwise flatness factor growing exponentially in $d$.
In particular, the volumes in Lemma~\ref{lem:exist} give
\begin{align}
 \varepsilon^\infty_{\Lambda_{c,d}}(t_c)
 \ge 2^{d(\frac12\log_2 e-\eta+o(1))}-1,\quad \varepsilon^\infty_{\Lambda_{f,d}}(t_f)
 \ge 2^{d(\frac12\log_2 e-\eta+o(1))}-1, 
\end{align}
For every fixed $0<\eta<\frac12\log_2 e$, these factors diverge,
while the integrated flatness factors vanish.

Increasing the smoothing scale can avoid this lower-bound blowing-up,
but the required increase persists asymptotically. Take the coarse lattice as an example, at a scale $a t_c$,
\begin{align}
 \varepsilon^\infty_{\Lambda_{c,d}}(a t_c)
 &\ge\left(\frac{e\,2^{-2\eta+o(1)}}{a^2}\right)^{d/2}-1.
\end{align}
Thus every fixed $a<\sqrt e\,2^{-\eta}$ still gives exponential
growth. As $\eta\downarrow0$, the necessary scale factor approaches
$\sqrt e$. The conditional Gaussian scales in Section~\ref{sec:translatingGaussian} are fixed
by the optimal couplings, so changing those scales would require a
corresponding change to the coupling and the performance deviates from the optimal Gaussian reference.

There does exist a sufficient result for $\varepsilon^\infty$ from the
Construction~A ensemble in 
\cite[Theorem~1 and Appendix~II]{ling2014semantically}, if we instead choose suboptimal lattice scaling parameters.
For any fixed $\zeta>0$, choose nested random linear codes over
a common prime field so that the lifted lattices have volumes
\begin{align}
 \frac1d\log_2 V(\Lambda_{c,d})
 &=\frac12\log_2(2\pi t_c^2)-\zeta+o(1),\quad \frac1d\log_2 V(\Lambda_{f,d})
 &=\frac12\log_2(2\pi t_f^2)-\zeta+o(1).
\end{align}
Each marginal lattice belongs to the corresponding Construction~A
ensemble, whose expected pointwise flatness vanishes exponentially
below the $2\pi$ volume-to-noise threshold. Applying the ensemble
bound to the sum of the two flatness factors therefore yields a
nested pair with
$\varepsilon^\infty_{\Lambda_{c,d}}(t_c)
+\varepsilon^\infty_{\Lambda_{f,d}}(t_f)\to0$.
The common volume slack preserves the required asymptotic nesting
ratio. Substituting these volumes into \eqref{eq:rate} gives a
communication-rate guarantee of
$R+\frac12\log_2 e+\zeta+o(1)$.
For the posterior-sampling construction considered here, these
smaller lattice volumes incur an asymptotic communication-rate
loss of $\frac12\log_2 e$ bits per sample as $\zeta\downarrow0$.
Consequently, imposing vanishing pointwise flatness at the prescribed
conditional Gaussian scales yields a suboptimal Gaussian RDP scheme.

\subsection{The Incompatible Requirements in the PD-LTC Proof}

Fix $0<\nu<\sigma^2$ and define
\begin{align}
 t^2&=\frac{(\sigma^2-\nu)\nu}{\sigma^2}.
\end{align}
The quantity $\epsilon_z$ in
\cite[Eq.~(92)]{lei2026optimal} is the pointwise flatness
factor of the coding lattice at this scale. The proof of Lemma~D.5
chooses the fundamental volume as
\begin{align}
 V(\Lambda_d)
 &=\left(2\pi e\,t^2(1+\epsilon_2(d))\right)^{d/2},
 \qquad \epsilon_2(d)\to0.
 \label{eq:lei-volume-choice}
\end{align}
The proof of Theorem~D.6, restating Theorem~4.5, subsequently asserts
vanishing $\epsilon_z$ for its selected polar lattices. Substitution
of \eqref{eq:lei-volume-choice} into
\eqref{eq:pointwise-volume-lower-bound} yields instead
\begin{align}
 \epsilon_z
 =\varepsilon^\infty_{\Lambda_d}(t)
 &\ge\left(e(1+\epsilon_2(d))\right)^{d/2}-1 \nonumber\\
 &=\exp\!\left(\frac d2+o(d)\right)-1
 \longrightarrow\infty.
\end{align}
The prescribed volume and the asserted vanishing pointwise flatness
therefore cannot hold for the same lattice sequence. This issue 
applies to every lattice family. Consequently, this step of the
purported proof does not establish the claimed achievability result
for their proposed private-dither lattice transform code (PD-LTC).

The invocation of the polar RD construction requires particular care.
Proposition~1 of \cite{liu2021polar} makes the pointwise flatness of
the fine scalar lattice underlying its partition chain small by
reducing that lattice's spacing, but it does not assert vanishing
pointwise flatness of the final high-dimensional coding lattice at
the volume in \eqref{eq:lei-volume-choice}. 

\subsection{The PD-LTC Encoding Procedures}

The PD-LTC construction uses nearest-neighbor quantization with a
deterministic analysis transform. In the scalar-transform setting of
its proof, its label is $Q_\Lambda(\alpha X)$ with
$\alpha=(\sigma^2-\nu)/\sigma^2$. Its probabilities are
\begin{align}
 \Prb\{Q_\Lambda(\alpha X)=\lambda\}
 &=\int_{\lambda+\mathcal V_0(\Lambda)}
                      f_{\alpha\sigma}(y)\,dy,
 \qquad\lambda\in\Lambda,
\end{align}
where $\mathcal V_0(\Lambda)$ is the Voronoi region of the origin.
The proof relates these cell probabilities to a lattice Gaussian by
considering MAP recovery of an auxiliary lattice-Gaussian variable
from an additive Gaussian observation.

Our encoder samples from the discrete Gaussian in
\eqref{eq:encoder}. Given $(X,U,J)$, its conditional law agrees
exactly with the corresponding conditional law of the Gaussian
reference, as established in Section~\ref{sec:Gaussiancoupling}.
This identity makes integrated flatness sufficient for the joint-law
comparison in \eqref{eq:tvexact}. The resulting moment and perception
estimates then support the deterministic shift schedule in Section~\ref{sec:derandomization}.
Applying integrated flatness to nearest-neighbor encoding would require
a separate analysis of the induced cell probabilities and their joint
law with the source. It is still an open question whether a
different analysis can establish the claimed performance for the nearest-neighbor
encoding procedure.

\bibliographystyle{ieeetr}
\bibliography{rdp}
\end{document}